\documentclass[pdflatex,sn-basic,Numbered,iicol]{sn-jnl}

\usepackage{graphicx}
\usepackage{multirow}
\usepackage{amsmath,amssymb,amsfonts}
\usepackage{booktabs}
\usepackage{makecell}
\usepackage[title]{appendix}
\usepackage{textcomp}

\begin{document}

\title[Cultural Dimensions and Public Responses to Generative AI]{Which Aspects of Public Responses to Generative AI Are Associated with National Cultural Dimensions? A 39-Country Comparison of YouTube Comments}

\author*[1]{\fnm{Shinichi} \sur{Honna}}\email{honna-shinichi@jaist.ac.jp}
\author[2]{\fnm{Tsukasa} \sur{Tanihara}}\email{tanihara@fc.ritsumei.ac.jp}
\author*[3]{\fnm{Taichi} \sur{Murayama}}\email{murayama-taichi-bs@ynu.ac.jp}

\affil*[1]{\orgname{Japan Advanced Institute of Science and Technology}, \orgaddress{\city{Nomi}, \state{Ishikawa}, \country{Japan}}}
\affil[2]{\orgname{Ritsumeikan University}, \orgaddress{\city{Kyoto}, \country{Japan}}}
\affil*[3]{\orgname{Yokohama National University}, \orgaddress{\city{Yokohama}, \state{Kanagawa}, \country{Japan}}}

\abstract{How the public responds to generative AI (GAI) may shape its adoption and governance. Previous cross-national studies have linked attitudes and perceptions of AI to national cultural dimensions, but it remains unclear which aspects of broader public responses are associated with culture. Public responses can differ in what people discuss and in how favorably they discuss it, and differences in favorability may reflect either a general tendency across issues or responses specific to particular issues. We therefore ask how similar countries are in what they discuss about GAI and how favorably they discuss it, and where associations with national culture appear within these response patterns. We analyzed GAI-related YouTube comments visible in searches from 39 countries, sorted them into eight issue groups, and measured how much each issue group was discussed (GAI Interest) and how favorably it was discussed (GAI Sentiment). We further distinguished each country's average sentiment across issues (general GAI Sentiment) from its distinctive sentiment toward particular issues (issue-specific GAI Sentiment). Countries were broadly similar in both GAI Interest and GAI Sentiment. ``Learning and Education'' was the most favorably discussed issue group in 37 of the 39 countries, whereas ``Risk, Society, and Governance'' was the least favorably discussed in all 39. Hofstede's six cultural dimensions were jointly associated with general GAI Sentiment, accounting for 28\% of its between-country variation, while showing little association with GAI Interest or issue-specific GAI Sentiment. These findings suggest that the cross-national differences associated with culture are broad rather than issue-specific.}

\maketitle

\section{Introduction}

Generative AI (GAI) systems have rapidly moved beyond specialized domains and are increasingly becoming part of the daily lives of general users. Tools such as ChatGPT are now widely known and much debated in the news and on social media \cite{ryazanov2024chatgpt, ray2023chatgpt, miyazaki2024public, xu2024public}. GAI is also entering domains that matter to people's lives, such as education and work. How the public responds to GAI may therefore affect how widely it is used and how it is regulated.

GAI technologies are globally available, but the social and institutional settings in which they are received differ between countries. For example, GAI is governed separately by countries and regions, as with the EU AI Act and the approach of the United States \cite{kutscher2025eu, davtyan2025us}. Public responses to GAI, such as attitudes toward it and its acceptance, are therefore expected to differ between countries. Cross-national comparisons of attitudes and of technology acceptance have often related such differences to national culture \cite{taras2010examining, jan2024hofstede}, by which we mean the values and ways of thinking that tend to prevail among the people of a nation and that distinguish them from the people of other nations \cite{hofstede2001culture}. These studies have often represented national culture by cultural dimensions. Cultural dimensions describe which states the people of a country tend to regard as desirable in social matters such as the distribution of power \cite{hofstede2001culture}. Among the most widely used are Hofstede's six dimensions \cite{hofstede2010cultures, minkov2011evolution}.

Studies that have related cultural dimensions to attitudes toward AI have each measured only one aspect of these attitudes. Rauchfleisch et al.\ analyzed tweets about ChatGPT from users in 117 countries. Users in countries scoring higher on Hofstede's individualism or uncertainty avoidance dimensions were less likely to express a positive stance toward ChatGPT \cite{rauchfleisch2025winning}. Wilczek et al.\ examined how people perceive the risks of AI in a survey of ten European countries. People in countries with higher uncertainty avoidance were more likely to perceive AI risks as a lack of accountability \cite{wilczek2025government}. Rauchfleisch et al.\ measured users' overall attitude, that is, whether they were for or against ChatGPT as a whole, whereas Wilczek et al.\ measured how one issue, risk, is perceived. Because neither study divided public responses into aspects, these studies cannot tell in which aspect of public responses to GAI an association with cultural dimensions appears.

Identifying where an association with cultural dimensions appears requires dividing public responses into components, because public responses to GAI can differ both in what people discuss and in how favorably they discuss it. People discuss GAI in relation to multiple issues, such as education, creative production, and the risks of AI, and how favorably GAI is discussed is likely to differ among these issues. In education, GAI has been presented as a tool that supports learning \cite{ray2023chatgpt, dai2025university} and is therefore likely to be discussed favorably. In creative production, by contrast, illustrators on Twitter have expressed strongly negative sentiment toward GAI, mainly out of concern about the unethical use of artworks in building AI \cite{miyazaki2024public}, and comments suspecting that artworks were made with AI have become more negative over time \cite{matatov2024examining}. News coverage has also come to associate AI more closely with dangers and risks \cite{ryazanov2024chatgpt}. On these issues, GAI is likely to be discussed unfavorably. How favorably GAI is discussed in a country as a whole therefore depends both on how much each issue is discussed and on how favorably each issue is discussed. Two countries may differ in their overall favorability because they discuss the issues in different proportions, or because they discuss the same issues with different favorability. A measure of overall attitude cannot distinguish these two differences.

To distinguish these two differences, we divide public responses to GAI into how much each issue is discussed, which we call GAI Interest, and how favorably each issue is discussed, which we call GAI Sentiment. Differences between countries in GAI Sentiment can also take two forms. A country may discuss every issue more favorably, or less favorably, than other countries do, or it may differ from other countries only on particular issues; for example, it may discuss only the risks of AI less favorably. To separate these two forms, we further divide GAI Sentiment into general GAI Sentiment, which is common to all issues within a country, and issue-specific GAI Sentiment, which differs from issue to issue. This framework divides public responses into three aspects, GAI Interest, general GAI Sentiment, and issue-specific GAI Sentiment, and makes it possible to identify in which of these aspects an association with cultural dimensions appears.

We therefore first ask how similar countries are in GAI Interest and GAI Sentiment, because cultural dimensions vary only between countries and can be associated only with the differences between them. We then ask whether the differences between countries in each of the three aspects are associated with cultural dimensions. We address the following research questions:
\begin{itemize}
\item \textbf{RQ1:} To what extent are countries similar in how much they discuss each issue (GAI Interest) and how favorably they discuss each issue (GAI Sentiment)?
\item \textbf{RQ2:} Are cultural dimensions associated with the differences between countries in (a) GAI Interest, (b) general GAI Sentiment, or (c) issue-specific GAI Sentiment?
\end{itemize}

Measuring GAI Interest and GAI Sentiment in many countries requires data on the discussion of GAI in each country. We use YouTube comments from 39 countries as such data, because YouTube provides a common platform on which GAI-related videos and discussions can be collected using the same search procedure across countries and languages. We grouped the issues raised in the comments into eight issue groups, such as \textit{Learning and Education} and \textit{Risk, Society, and Governance}. For each combination of country and issue group, we computed GAI Interest as the share of the country's comments that fall in the issue group and GAI Sentiment as the mean sentiment of these comments.

We found that countries were largely similar in how much and how favorably they discussed each issue group (RQ1). For GAI Interest, \textit{AI in General}, \textit{Creative Work and Entertainment}, \textit{Learning and Education}, and \textit{Products and Companies} received the largest shares of the discussion in many countries, and \textit{Future of Humanity} and \textit{Risk, Society, and Governance} the smallest. For GAI Sentiment, \textit{Learning and Education} was the most favorably discussed issue group in 37 countries, and \textit{Risk, Society, and Governance} was the least favorably discussed in all 39. Despite these broad similarities, some differences between countries remained in all three aspects, and we examined whether these differences were associated with Hofstede's six dimensions (RQ2). The six dimensions as a set were associated with general GAI Sentiment, whereas their associations with GAI Interest and issue-specific GAI Sentiment were not significant. Of the six dimensions, individualism and masculinity had the largest slopes for general GAI Sentiment, both negative.

This study makes three contributions. First, it presents a framework that divides responses to GAI into GAI Interest and GAI Sentiment, and GAI Sentiment into general and issue-specific GAI Sentiment. This framework makes it possible to distinguish where an association with cultural dimensions appears in responses to GAI. Second, it uses large, comparable multilingual data from a single platform. Third, it shows that which issues of GAI are discussed most, and which are discussed favorably or unfavorably, is largely the same across countries, and that cultural dimensions are associated with general GAI Sentiment. Earlier studies related differences between countries in overall attitudes toward AI to cultural dimensions. Our results suggest that these differences lie mainly in general GAI Sentiment.

\section{Data}

To measure GAI Interest and GAI Sentiment in 39 countries, we used the comments on YouTube videos returned to searches for GAI made from within each country. To relate the differences between countries to national culture, we used the countries' scores on Hofstede's six dimensions.

\subsection{YouTube Comment Data}

We collected the data from publicly accessible YouTube pages between 17 and 18 October 2026. The searches covered videos published from January 2018 to September 2026. We collected only information that YouTube displayed publicly at that time. This information covered search results (video identifiers, titles, and ranks), video metadata, comment text, the displayed posting time, and like and reply counts. It also covered the displayed account name and channel identifier of each comment.

Table~\ref{tab:video_comment_counts} lists the 39 countries by region. They consist of two countries in Northern America, three in Latin America, 22 in Europe, Turkey, eight in Eastern and South-eastern Asia, two in Oceania, and South Africa. We selected countries from several world regions, and each selected country met the following conditions. First, scores on Hofstede's six dimensions are available for the country. Second, a local-language term for generative AI could be specified. Third, the searches could be made from an internet address located in the country.

For each country, we searched YouTube from an internet address located in that country. We searched for two forms of the local-language term for generative AI: an abbreviated form and a full form. In English, for example, these forms are ``Generative AI'' and ``Generative artificial intelligence'' (Online Resource 1 lists all terms). For countries that share a language, we used the same terms. We searched month by month and restricted each query to videos published in that month. In this way, the data include videos from the whole period, not only those ranked highly at the time of collection. For every video returned, we downloaded all comments and replies that YouTube displayed (details in Appendix~\ref{app:collection}).

The searches returned 119,327 distinct videos, and 45,686 of them had at least one comment. In total, we obtained 2,178,273 comments. Of the distinct videos, 58,060 (48.7\%) were returned to two or more countries, particularly to countries that share a search term.

When a video was returned to several countries, we included its comments in the data of each of those countries. We did so because the comments were part of what each country's search made visible. A comment written in one country may therefore appear in the data of another country. Counted in this way, the data contain 6,501,126 comment records (Table~\ref{tab:video_comment_counts}). We do not observe the location of the commenters, and the same video can be returned to searches from several countries. Therefore, the data describe the discussion that each country's searches make visible, not the opinions of each country's residents.

\begin{table*}[htbp]
\centering
\caption{Videos and comment records by country}
\label{tab:video_comment_counts}
{\footnotesize
\begin{tabular}{lrrrrr}
\toprule
Country & \makecell[r]{Search-result\\videos} & \makecell[r]{Videos with\\comments} & \makecell[r]{Comment\\records} & \makecell[r]{After\\cleaning} & \makecell[r]{Analyzed\\records} \\
\midrule
\multicolumn{6}{l}{\textit{Northern America}}\\
\quad United States & 17,789 & 7,564 & 625,842 & 532,546 & 376,983\\
\quad Canada & 7,211 & 3,327 & 219,251 & 180,199 & 125,116\\
\multicolumn{6}{l}{\textit{Latin America}}\\
\quad Mexico & 10,923 & 3,749 & 186,087 & 155,777 & 94,398\\
\quad Chile & 10,736 & 3,687 & 183,735 & 152,114 & 91,532\\
\quad Peru & 10,724 & 3,687 & 183,949 & 153,726 & 93,139\\
\multicolumn{6}{l}{\textit{Northern Europe}}\\
\quad United Kingdom & 17,631 & 7,603 & 473,458 & 399,551 & 279,746\\
\quad Sweden & 3,102 & 923 & 31,077 & 26,548 & 16,525\\
\quad Norway & 2,261 & 795 & 31,193 & 26,636 & 18,364\\
\quad Finland & 1,128 & 378 & 10,569 & 8,574 & 5,213\\
\quad Denmark & 2,523 & 788 & 31,313 & 27,027 & 16,734\\
\multicolumn{6}{l}{\textit{Western Europe}}\\
\quad Germany & 7,561 & 3,629 & 178,113 & 150,301 & 99,302\\
\quad Austria & 5,910 & 2,755 & 131,138 & 108,983 & 71,939\\
\quad Switzerland & 7,433 & 3,566 & 187,320 & 158,965 & 105,834\\
\quad Netherlands & 7,302 & 3,065 & 112,295 & 91,497 & 63,128\\
\quad France & 7,494 & 2,898 & 140,145 & 117,369 & 77,760\\
\quad Luxembourg & 6,216 & 2,247 & 118,241 & 97,790 & 64,814\\
\multicolumn{6}{l}{\textit{Southern Europe}}\\
\quad Italy & 8,627 & 4,022 & 194,213 & 156,451 & 97,461\\
\quad Spain & 9,151 & 3,211 & 163,948 & 134,246 & 81,872\\
\quad Croatia & 1,361 & 474 & 10,405 & 8,783 & 5,415\\
\quad Serbia & 649 & 178 & 3,302 & 2,457 & 1,264\\
\multicolumn{6}{l}{\textit{Eastern Europe}}\\
\quad Poland & 4,843 & 2,120 & 73,699 & 64,018 & 43,163\\
\quad Czechia & 2,518 & 977 & 24,086 & 20,682 & 11,974\\
\quad Hungary & 2,965 & 940 & 24,649 & 21,896 & 13,268\\
\quad Romania & 6,040 & 2,927 & 139,904 & 109,430 & 67,820\\
\quad Moldova & 7,659 & 3,172 & 136,873 & 106,302 & 65,440\\
\quad Bulgaria & 2,485 & 1,550 & 92,162 & 76,029 & 47,231\\
\quad Ukraine & 3,399 & 1,601 & 57,077 & 47,232 & 31,101\\
\multicolumn{6}{l}{\textit{Western Asia}}\\
\quad Turkey & 2,815 & 1,321 & 86,240 & 72,973 & 30,005\\
\multicolumn{6}{l}{\textit{Eastern Asia}}\\
\quad Japan & 7,449 & 3,095 & 235,108 & 190,900 & 113,757\\
\quad Korea & 9,904 & 4,022 & 140,843 & 121,119 & 80,939\\
\quad Hong Kong & 10,850 & 2,908 & 66,116 & 57,946 & 35,635\\
\quad Taiwan & 8,105 & 2,256 & 54,459 & 48,326 & 28,278\\
\multicolumn{6}{l}{\textit{South-eastern Asia}}\\
\quad Singapore & 11,978 & 4,875 & 259,124 & 216,186 & 148,880\\
\quad Malaysia & 10,532 & 5,954 & 313,344 & 255,384 & 175,221\\
\quad Indonesia & 10,648 & 6,013 & 310,169 & 253,744 & 174,418\\
\quad Vietnam & 3,084 & 1,380 & 54,929 & 42,340 & 24,982\\
\multicolumn{6}{l}{\textit{Oceania}}\\
\quad Australia & 16,920 & 7,349 & 463,629 & 391,744 & 275,327\\
\quad New Zealand & 13,955 & 5,919 & 339,601 & 279,452 & 189,730\\
\multicolumn{6}{l}{\textit{Sub-Saharan Africa}}\\
\quad South Africa & 18,487 & 7,360 & 413,520 & 349,538 & 246,202\\
\midrule
Sum over countries & 300,368 & 124,285 & 6,501,126 & 5,414,781 & 3,589,910\\
Distinct videos & 119,327 & 45,686 & & & \\
\bottomrule
\end{tabular}}
\begin{minipage}{\textwidth}
{\footnotesize Note: Videos and comments returned to several countries are counted once in each country. Search-result videos are the distinct videos in the country's search results, including videos without comments. Analyzed records are the records assigned to one of the eight issue groups (see Analysis Methods). The 2,178,273 distinct comments correspond to the 6,501,126 records. Japan was searched directly, and the other countries through Tor exit relays in the country.}
\end{minipage}
\end{table*}

\subsection{Text Preprocessing, Language Detection, and Translation}

The collected comments were multilingual. We prepared them for the analyses in three steps: text preprocessing, language detection, and translation into English. First, we removed e-mail addresses, URLs, @mentions, time stamps, HTML entities, and emoji from the comment text. Second, we identified the language of each comment with the fastText language-identification model lid.176 \cite{joulin2016bag, joulin2016fasttext}. Of the distinct comments, 53.7\% were in English, followed by Japanese (7.5\%), Spanish (6.5\%), and Korean (5.6\%). After preprocessing, 38,960 comments contained no text, so we did not assign a language to them.

Third, we translated all non-English comments into English. Analyzing texts in their original languages can produce clusters that reflect linguistic or syntactic similarity rather than thematic similarity \cite{ulvcar2026mono, shah2024correlations}, so translation improves cross-national comparability. We used NLLB-200, a translation model that covers 200 languages \cite{nllb2024scaling}, and set the source language to the fastText label (settings in Appendix~\ref{app:collection}). In total, we translated 961,412 comments. NLLB-200 does not cover the languages of 7,799 comments. We left these comments untranslated and excluded them in the data cleaning described next. The English texts were the input for topic extraction and sentiment analysis.

\subsection{Data Cleaning}

Before topic extraction, we removed comment records that do not represent viewers' discussion of GAI or that cannot be assigned a topic reliably. We followed the five rules in Table~\ref{tab:cleaning}. We used fixed phrases to identify channel owners' stock replies, such as thanks for watching or notices that requested material has been sent. Such replies do not represent viewers' discussion. We also removed texts that appeared five or more times in the data of a country. These texts are copies posted under many videos, such as advertisements and stock replies without fixed phrases. The remaining three rules remove texts that cannot be used to identify a topic. These texts are degenerate translations in which the same words repeat, comments left untranslated, and texts of fewer than three words. After cleaning, 5,414,781 comment records (83.3\%) remained, and they correspond to 1,942,184 distinct comments.

\begin{table*}[htbp]
\centering
\caption{Comment records removed in cleaning}
\label{tab:cleaning}
{\footnotesize
\begin{tabular}{p{2.2cm}p{6.3cm}rr}
\toprule
Rule & Criterion & Records & Share \\
\midrule
Channel-owner stock reply & Contains a fixed phrase used by channel owners (thanks for watching, requested material sent, request to subscribe) & 84,396 & 1.3\%\\
Repeated text & The same normalized text appears five or more times among the records of the country & 701,584 & 10.8\%\\
Degenerate translation & Translation of 12 or more words in which fewer than 40\% of the words are distinct & 13,733 & 0.2\%\\
Untranslated & Language not covered by NLLB-200, or translation identical to the original text that fastText labels as non-English ($p \geq 0.8$) & 18,680 & 0.3\%\\
Too short & Fewer than three words in the (translated) English text & 267,952 & 4.1\%\\
\midrule
Kept & & 5,414,781 & 83.3\%\\
\bottomrule
\end{tabular}}
\begin{minipage}{\textwidth}
{\footnotesize Note: Shares are relative to the 6,501,126 collected comment records. A record that meets several criteria is counted under the first rule in the table.}
\end{minipage}
\end{table*}

\subsection{Hofstede's Six Cultural Dimensions}

We represented national culture with country-level scores on Hofstede's six dimensions \cite{hofstede2010cultures, minkov2011evolution}. From here on, we call them the six dimensions.
The six dimensions are Power Distance (PDI), Individualism vs.\ Collectivism (IDV), Masculinity vs.\ Femininity (MAS), Uncertainty Avoidance (UAI), Long-Term Orientation (LTO), and Indulgence vs.\ Restraint (IVR). PDI refers to the extent to which hierarchy and unequal distributions of power are accepted in society. IDV captures whether greater value is placed on individual autonomy or group belonging. MAS indicates whether competition and achievement are emphasized over cooperation and quality of life. UAI reflects the extent to which uncertainty and ambiguity are avoided. LTO measures the degree to which long-term adaptation and future-oriented thinking are prioritized. IVR represents whether gratification of desires is relatively permitted or restrained.

We used the 2015 release of the research data on the six dimensions, on a 0--100 scale, which the authors distribute at geerthofstede.com \cite{hofstede2010cultures}. We standardized each dimension across the 39 countries, so that regression slopes refer to a difference of one standard deviation. Appendix~\ref{app:collection} gives the sources of the scores for three countries and the correlations among the dimensions.

\section{Analysis Methods}

The analysis proceeded in four steps, which correspond to the subsections below. First, we extracted topics from the comments and grouped them into issue groups, because both research questions compare countries issue by issue (Section~\ref{sec:topics}). Second, we operationalized public responses as GAI Interest and GAI Sentiment for each country and issue group (Section~\ref{sec:measure}). Third, to answer RQ1, we described the patterns of the two measures across countries (Section~\ref{sec:describe}) and divided their variation into the differences between issue groups that are common to all countries, which we call the part shared by all countries, and the differences between countries (Section~\ref{sec:mixed_effects}). Fourth, to answer RQ2, we related the differences between countries to the six dimensions (Section~\ref{sec:culture}). Appendix~\ref{app:stats} gives the details of the models and tests.

\subsection{Topic Extraction and Issue Groups}
\label{sec:topics}

We first needed to identify the major issues discussed in the comment data in order to compare public responses to GAI across countries. A direct comparison of individual comments would be difficult to interpret, because the comments are short texts that cover a wide range of themes. We therefore grouped the comments into topics and the topics into issue groups, and we compared countries on the issue groups.

To find these issues, we took the English texts of the 1,942,184 distinct comments that remained after cleaning and clustered them into topics with BERTopic \cite{grootendorst2022bertopic}. We embedded the texts with the SentenceTransformers model \texttt{all-MiniLM-L6-v2} \cite{reimers2019sentence, wang2020minilm} and reduced the embeddings with UMAP \cite{mcinnes2018umap} (15 neighbors, five dimensions, minimum distance 0, cosine distance). We then clustered them with HDBSCAN \cite{campello2013density}, with a minimum cluster size of 2,356 comments (0.121\% of the comments). We extracted topic words from unigrams and bigrams after removing English stop words.

The model produced 71 topics, and HDBSCAN left 58.2\% of the comments outside any topic. We assigned each of these comments to the topic whose centroid was most similar to the comment's embedding. The centroid of a topic is the normalized mean embedding of its comments.

We then grouped the 71 topics into broader groups (Table~\ref{tab:groups}), so that we could compare countries on the issues of GAI rather than on individual topics. The authors assigned each topic to one group on the basis of its top words and representative comments. Eight groups concern issues of GAI, and we use them in the analyses. We call them \textit{issue groups} and refer to them as the issues of GAI. They are \textit{Learning and Education}, \textit{Creative Work and Entertainment}, \textit{Technology}, \textit{Products and Companies}, \textit{AI in General}, \textit{Work and Economy}, \textit{Future of Humanity}, and \textit{Risk, Society, and Governance}. Throughout the paper, we set the names of the issue groups in italics. We excluded the remaining 23 topics from the analyses for the following reasons. The three topics of \textit{Countries and Geopolitics} concern particular countries. The six topics of \textit{Reactions to Video Content} and the 14 topics of phatic reactions, such as thanks or greetings, do not represent issues of GAI. The analyses therefore use 1,245,864 distinct comments, or 3,589,910 comment records (Table~\ref{tab:video_comment_counts}). Appendix~\ref{app:topics} lists all topics with their top words and groups.

\begin{table*}[htbp]
\centering
\caption{Groups of topics}
\label{tab:groups}
{\footnotesize
\begin{tabular}{p{2.9cm}p{4.9cm}rrr}
\toprule
Group (label in figures) & Content & Topics & \makecell[r]{Distinct\\comments} & Records \\
\midrule
Learning and Education (Learning) & Courses, teachers, and exams; tutorials on programming and data science (Python, Selenium, regression, data sets); course comments in romanized Hindi & 7 & 171,875 & 670,507\\
Creative Work and Entertainment (Creative) & AI art and artists, music and voice, AI-generated video, painting and drawing, film, games, books and writing, advertising & 8 & 262,073 & 718,838\\
Technology (Technology) & Large language models, machine learning and neural networks, robots, technology and innovation, energy and self-driving cars, mathematics & 6 & 110,279 & 334,231\\
Products and Companies (Products) & ChatGPT, GPT, Gemini, Claude, chatbots, OpenAI, Google search, NVIDIA GPUs, Apple, Photoshop, translation tools, prices and subscriptions, Elon Musk & 14 & 196,101 & 530,922\\
AI in General (AI in general) & AI and humans in general, intelligence and consciousness, generative AI as such, the usefulness of AI & 4 & 281,794 & 781,443\\
Work and Economy (Work) & Money, jobs, and markets; medicine and doctors; programming as an occupation & 3 & 95,669 & 246,060\\
Future of Humanity (Future) & The future of humanity, artificial general intelligence, Terminator and Skynet & 3 & 66,475 & 157,569\\
Risk, Society, and Governance (Risk \& society) & Law, government, and politics; the internet, social media, and privacy; news media and fake news & 3 & 61,598 & 150,340\\
\midrule
Countries and Geopolitics$^a$ (Geopolitics) & China and the United States; Japan and Korea; Russia, Ukraine, and Poland & 3 & 38,010 & 66,571\\
Reactions to Video Content$^a$ (Video content) & Comments on the people, food, clothing, religion, family, or claims shown in a video & 6 & 212,990 & 495,864\\
Phatic reactions$^b$ (Excluded) & Thanks for the video, explanation, tutorial, or interview; greetings; laughter; ``wow''; years (``2025'', ``years ago'') & 14 & 445,320 & 1,262,436\\
\bottomrule
\end{tabular}}
\begin{minipage}{\textwidth}
\footnotesize
Note: $^a$, $^b$ Excluded from the analyses: $^a$ because they concern particular countries (\textit{Countries and Geopolitics}) or do not represent issues of GAI (\textit{Reactions to Video Content}), $^b$ because they are phatic reactions. Records count a comment once in each country whose search returned its video.
\end{minipage}
\end{table*}

\subsection{Operationalizing Public Responses: GAI Interest and GAI Sentiment}
\label{sec:measure}

GAI Interest and GAI Sentiment are defined for each country and issue, so we analyze the comment records by combinations of a country and an issue group. We call such a combination a \textit{cell} and use it as the unit of analysis. The data of each country consist of the comment records on the videos returned to that country's searches. In Section~\ref{sec:topics}, we assigned each record used in the analyses to one of the eight issue groups. The comment records of a country are therefore divided into eight cells. For example, the data of Japan are divided into the cell of Japan and \textit{Learning and Education}, the cell of Japan and \textit{Creative Work and Entertainment}, and so on. With eight cells for each of the 39 countries, there are 312 cells, each containing between 43 and 95,126 records (median 6,286).

We compute one value of GAI Interest and one value of GAI Sentiment for each cell. GAI Interest of a cell is the share of the country's comment records that fall in the cell. GAI Sentiment of a cell is the mean sentiment of the records in the cell. The following subsections describe how we computed each.

\subsubsection{Measuring GAI Interest}

\textit{GAI Interest} is intended to capture how much of the discussion on a country's search results is devoted to a particular issue group. We measured it as the share of the issue group among the country's comment records in the eight issue groups:
\[
\mathrm{Interest}_{i,g} = \frac{O_{i,g}}{\sum_{h} O_{i,h}}.
\]
Here, $O_{i,g}$ denotes the number of comment records from country $i$ assigned to issue group $g$, and the sum runs over the eight issue groups. $\mathrm{Interest}_{i,g}$ is thus the proportion of the country's comments in the eight issue groups that concern issue group $g$.

We used the share rather than the number of comments because the comments on a video come from viewers anywhere. The number of comments that a country's search results carry therefore depends on how many people watch the returned videos, not only on the interest of the country's users. The number of comments per search-result video, summed over the eight issue groups, ranged from 1.95 in Serbia to 21.2 in the United States. Dividing by the country's total removes this overall volume. GAI Interest thus measures how much of a country's discussion each issue receives, not how much GAI is discussed. We analyzed GAI Interest on the log scale because the shares range from 2.2\% to 35.4\% and differences between them are best read as ratios. We added no constant before taking logarithms, because every cell contains at least 43 records.

\subsubsection{Measuring GAI Sentiment}

Whereas \textit{GAI Interest} captures how much each issue is discussed, \textit{GAI Sentiment} captures how favorably it is discussed. We measured it as the mean sentiment of the comments on an issue. We first estimated the sentiment expressed in each comment and then averaged these estimates within each cell. We use GAI Sentiment here as a measure of how favorably an issue is discussed in the comments, not as a measure of the commenters' acceptance of GAI. For example, a comment that criticizes something other than GAI, such as a crime reported in a video, also lowers GAI Sentiment.

We estimated the sentiment of each comment by applying the Transformer-based sentiment classifier \texttt{cardiffnlp/\allowbreak twitter\allowbreak-roberta\allowbreak-base\allowbreak-sentiment\allowbreak-latest} \cite{loureiro2022timelms} (hereafter, the English model) to the English text. For an individual comment $d$, we define the sentiment score as
\[
s(d) = P_{\mathrm{pos}}(d) - P_{\mathrm{neg}}(d),
\]
where $P_{\mathrm{pos}}(d)$ and $P_{\mathrm{neg}}(d)$ denote the predicted probabilities of positive and negative sentiment, respectively. This score ranges from $-1$ to $+1$.

We averaged the comment-level sentiment scores within each cell to obtain a country-level measure of GAI Sentiment for each issue group. Let $\mathcal{C}_{i,g}$ denote the set of comment records in country $i$ assigned to issue group $g$. GAI Sentiment of the cell is then
\[
\bar{s}_{i,g}
= \frac{1}{|\mathcal{C}_{i,g}|}
\sum_{d \in \mathcal{C}_{i,g}} s(d).
\]

To distinguish differences between countries that extend to all issues from those limited to particular issues, we divide GAI Sentiment of each cell into four terms:
\begin{equation}
\begin{split}
\bar{s}_{i,g} = {} & \mu + (\bar{s}_{\cdot g}-\mu) + (\bar{s}_{i\cdot}-\mu) \\
& + (\bar{s}_{i,g}-\bar{s}_{i\cdot}-\bar{s}_{\cdot g}+\mu),
\end{split}
\label{eq:decomposition}
\end{equation}
where $\mu$ is the mean of GAI Sentiment over the 312 cells, $\bar{s}_{\cdot g}$ is the mean of issue group $g$ over the 39 countries, and $\bar{s}_{i\cdot}$ is the mean of country $i$ over the eight issue groups. The second term is how much issue group $g$ differs from the mean of all cells. Because this difference is the same in every country, it is the part shared by all countries. We call the country mean $\bar{s}_{i\cdot}$ the \textit{general GAI Sentiment} of country $i$, and the third term is its difference from $\mu$. We call the fourth term the \textit{issue-specific GAI Sentiment} of the cell. It shows how much more or less favorably country $i$ discusses issue group $g$ than the part shared by all countries and the country's general GAI Sentiment would imply.

\subsection{Describing the Patterns across Countries}
\label{sec:describe}

To answer RQ1, we described how GAI Interest and GAI Sentiment vary across issues in each country before modeling them.
We displayed each measure as a heatmap of the 312 cells, with countries as rows and issue groups as columns. The heatmaps show whether the same issues are discussed most, and most favorably, in every country, and where countries deviate from the common pattern. We computed the Spearman rank correlation between the values of the eight issue groups for every pair of countries (741 pairs). These correlations summarize whether the eight issue groups, ordered by their values, appear in a similar order in different countries. We applied principal component analysis (PCA) to each matrix to summarize how countries differ. A first component with loadings of the same sign on all issues indicates that countries differ mainly in the same direction on every issue. By contrast, a component with loadings of opposite signs indicates that they differ in which issues are discussed more, or more favorably. For the PCA, we standardized each of the eight issue groups across the 39 countries (GAI Interest on the log scale). We set the sign of each component so that its loadings sum to a positive value.

\subsection{Dividing the Variation into the Part Shared by All Countries and Differences between Countries}
\label{sec:mixed_effects}

To quantify how similar countries are in GAI Interest and GAI Sentiment (RQ1), we divide the variation in the cells into the part shared by all countries and the differences between countries. For GAI Sentiment, we further divide the differences between countries into differences in general GAI Sentiment and differences in issue-specific GAI Sentiment. The proportion of the variation that is shared by all countries answers RQ1. Section~\ref{sec:culture} relates the differences between countries to the six dimensions (RQ2a for GAI Interest, RQ2b for general GAI Sentiment, and RQ2c for issue-specific GAI Sentiment). The differences between countries also contain sampling error, which we estimate separately.

To estimate these parts, we fitted a linear mixed-effects model, the \textit{baseline model}, to the 312 cells. We fitted it separately for GAI Interest (on the log scale) and for GAI Sentiment. The issue group and the country enter as crossed random intercepts, and the six dimensions enter as fixed effects. For GAI Interest, the model has no country random intercept (Appendix~\ref{app:stats}). The model is
\begin{align}
y_{i,g}
= \beta_0
+ \sum_{k=1}^{6}\beta_k X_{k,i}
+ u_i + v_g + \varepsilon_{i,g},
\label{eq:mixed_model_crossed}
\end{align}
where $y_{i,g}$ is GAI Interest or GAI Sentiment of country $i$ in issue group $g$, and $X_{k,i}$ is the standardized score of country $i$ on dimension $k$. The term $u_i$ is the country random intercept, $v_g$ is the issue-group random intercept, and $\varepsilon_{i,g}$ is the residual. The issue-group intercept is the part shared by all countries. The fixed effects and the country intercept together correspond to general GAI Sentiment (Eq~\ref{eq:decomposition}). The residual contains the differences between countries in GAI Interest or in issue-specific GAI Sentiment, together with sampling error. We use this model to report the share of each component in the total variance \cite{nakagawa2013general} and the slopes of the six dimensions for general GAI Sentiment (Table~\ref{tab:baseline}). We estimated the sampling error with a bootstrap over the 119,327 search-result videos, so that we could separate it from the residual. Appendix~\ref{app:stats} describes the estimation, the treatment of GAI Interest, and the bootstrap. We test the associations with the six dimensions in two stages, described in Section~\ref{sec:culture}.

\subsection{Relating the Differences between Countries to the Six Dimensions}
\label{sec:culture}

RQ2 asks whether the six dimensions are associated with the differences between countries in GAI Interest (RQ2a), general GAI Sentiment (RQ2b), and issue-specific GAI Sentiment (RQ2c). To distinguish an association with general GAI Sentiment from an association with issue-specific GAI Sentiment, we tested the associations in two stages, which correspond to the two steps between three nested models (Appendix~\ref{app:stats}). The first model, M0, contains the issue groups and, for GAI Sentiment, a country random intercept, but not the six dimensions. The second model, M1, adds the six dimensions with slopes common to all issue groups, which describe how each country's mean over the eight issue groups varies with each dimension. For GAI Sentiment, this country mean is general GAI Sentiment. The third model, M2, lets the slope of each dimension differ by issue group. The first stage asks whether the six dimensions are associated with the country means (M1 against M0), and for GAI Sentiment it answers RQ2b. The second stage asks whether the six dimensions are associated with the differences between countries that vary by issue group beyond the country means (M2 against M1), and it answers RQ2a for GAI Interest and RQ2c for GAI Sentiment.

We carried out both stages as regressions on the six dimensions and assessed them with permutation tests. In the first stage, we regressed the country means on the six dimensions. In the second stage, we removed from the 312 cells the part shared by all countries and the country means, and we regressed the remaining differences on the six dimensions separately by issue group. This regression jointly tests the deviations of the 48 slopes, one for each dimension in each issue group, from the common slopes (42 degrees of freedom). For both stages, we report the $F$ statistic, which tests whether the six dimensions are jointly associated with these differences, and adjusted $R^2$, which gives the share of these differences that the six dimensions account for. Because the six dimensions vary only among 39 countries and the eight cells of a country are not independent of one another, we obtained the $p$-values from permutation tests. In these tests, we reassigned the countries' profiles on the six dimensions among the countries, so that the eight cells of each country stayed together and the correlations among the six dimensions were kept.

To see the direction of the associations, we report the slopes of the six dimensions for general GAI Sentiment (Table~\ref{tab:baseline}) and the slope of each dimension in each issue group, which we call the per-group slopes (Appendix~\ref{app:slopes}). We estimated the 48 per-group slopes with an interaction model, which is M2, and tested each against zero (Appendix~\ref{app:stats}). We applied the Holm adjustment over the six dimensions and over the 48 slopes, respectively. We interpret the per-group slopes as exploratory because 48 slopes are estimated from 39 countries. As robustness checks, we repeated the tests with one country left out at a time. We also repeated them with sentiment measured on the original texts by a multilingual model instead of on the translations. Appendices~\ref{app:stats} and~\ref{app:robust} give the details of the tests, a comparison of nested models, and the robustness checks.

\section{Results}

We first describe how similar the countries are in their patterns of GAI Interest and GAI Sentiment across issue groups and quantify how much of the variation in the two measures is shared by all countries (RQ1). We then report the associations of the six dimensions with GAI Interest (RQ2a), general GAI Sentiment (RQ2b), and issue-specific GAI Sentiment (RQ2c). Fig~\ref{fig:heatmap_topic_sentiment} shows GAI Interest and GAI Sentiment by country and issue group.

\subsection{Patterns of GAI Interest and GAI Sentiment across Countries (RQ1)}

\begin{figure*}[htbp]
  \centering
  \includegraphics[width=0.85\textwidth]{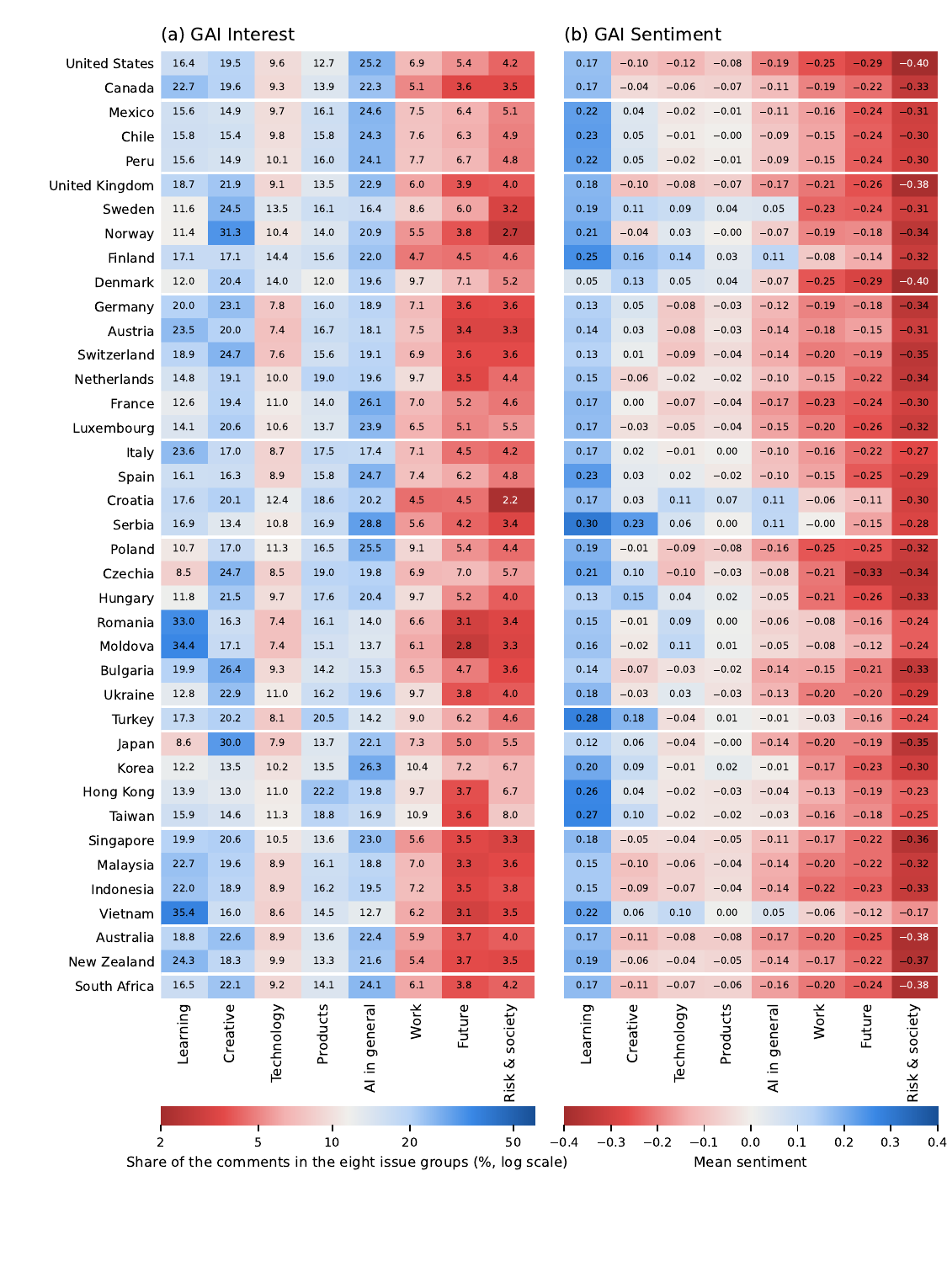}
  \caption{Heatmaps of GAI Interest (a) and GAI Sentiment (b) by country and issue group. Note: Countries are grouped by region. The eight issue groups are ordered by their mean GAI Sentiment. For GAI Interest, cells show the share (\%) of the country's comments in the eight issue groups. The color scale is logarithmic and centered at the median cell; blue indicates a larger share. For GAI Sentiment, blue indicates positive and red negative mean sentiment.}
  \label{fig:heatmap_topic_sentiment}
\end{figure*}

\begin{figure*}[htbp]
  \centering
  \includegraphics[width=0.9\textwidth]{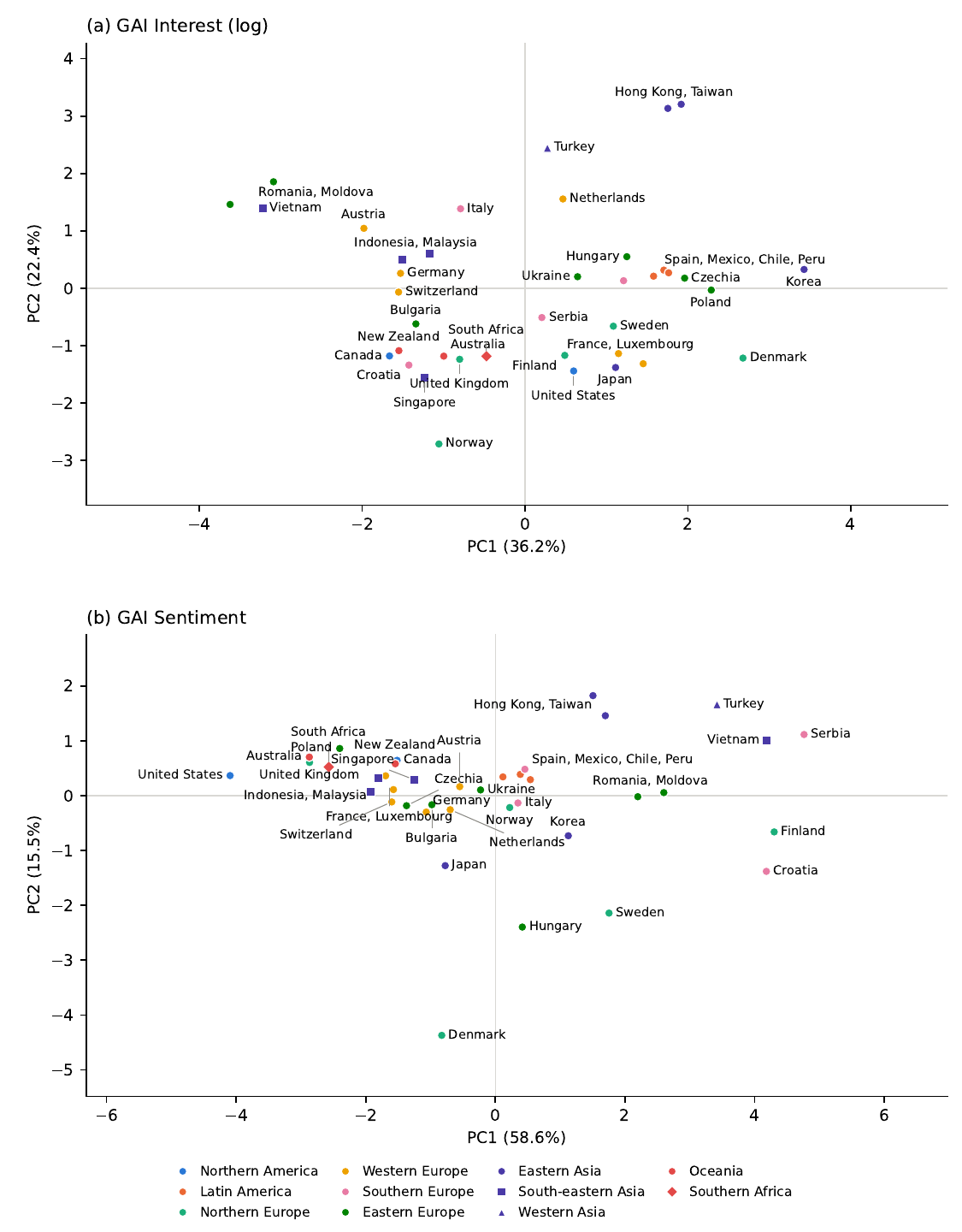}
  \caption{PCA of GAI Interest (a, log shares) and GAI Sentiment (b). Note: Each issue group was standardized across the 39 countries. Colors and markers indicate regions. Countries searched in the same language are labeled together when their points nearly coincide.}
  \label{fig:pca}
\end{figure*}

To answer RQ1, we first compared which issue groups received more or less discussion in each country (GAI Interest; Fig~\ref{fig:heatmap_topic_sentiment}a). These issue groups were largely the same across countries. \textit{AI in General}, \textit{Creative Work and Entertainment}, \textit{Learning and Education}, and \textit{Products and Companies} received large shares in most countries (16--21\% on average), whereas \textit{Future of Humanity} and \textit{Risk, Society, and Governance} received small shares (4--5\%). The ranking of the issue groups was also similar across countries (median Spearman rank correlation 0.88), and countries searched with the same term had nearly identical shares, because they shared most of their search-result videos. Where the shares differed between countries, they differed mainly in how much of the discussion went to \textit{Learning and Education} rather than to \textit{Future of Humanity}, \textit{Risk, Society, and Governance}, and \textit{Work and Economy} (Fig~\ref{fig:pca}a, Table~\ref{tab:pca}). The share of \textit{Learning and Education}, for example, ranged from 8.5\% to 35.4\%.

\begin{table*}[htbp]
\centering
\caption{PCA loadings of the eight issue groups}
\label{tab:pca}
{\footnotesize
\begin{tabular}{lrrrr}
\toprule
 & \multicolumn{2}{c}{GAI Interest (log share)} & \multicolumn{2}{c}{GAI Sentiment} \\
\cmidrule(lr){2-3}\cmidrule(lr){4-5}
Group & PC1 & PC2 & PC1 & PC2 \\
\midrule
Explained variance & 36.2\% & 22.4\% & 58.6\% & 15.5\% \\
\midrule
Learning & $-0.488$ & $0.210$ & $0.237$ & $0.590$\\
Creative & $-0.129$ & $-0.401$ & $0.324$ & $-0.223$\\
Technology & $0.313$ & $-0.228$ & $0.381$ & $-0.307$\\
Products & $0.070$ & $0.543$ & $0.361$ & $-0.502$\\
AI in general & $0.322$ & $-0.402$ & $0.426$ & $-0.147$\\
Work & $0.356$ & $0.432$ & $0.394$ & $0.291$\\
Future & $0.473$ & $-0.134$ & $0.332$ & $0.190$\\
Risk \& society & $0.434$ & $0.285$ & $0.342$ & $0.336$\\
\bottomrule
\end{tabular}}
\begin{minipage}{\textwidth}
{\footnotesize Note: Each issue group was standardized across the 39 countries. The sign of each component was set so that its loadings sum to a positive value.}
\end{minipage}
\end{table*}

Which issue groups were discussed more or less favorably (GAI Sentiment) was even more similar across countries than which issue groups received more or less discussion (Fig~\ref{fig:heatmap_topic_sentiment}b). \textit{Learning and Education} was the most favorably discussed issue group in 37 of the 39 countries, and \textit{Risk, Society, and Governance} the least favorably discussed in all 39 (median rank correlation 0.93, against 0.88 for GAI Interest). Differences between countries were much smaller than differences between issue groups (standard deviations of 0.046 across countries and 0.155 across issue groups), and they lay mainly in general GAI Sentiment, which is common to all issues (Fig~\ref{fig:pca}b, Table~\ref{tab:pca}).

\subsection{The Part Shared by All Countries and Differences between Countries (RQ1)}

To quantify the similarity between countries described above, we divided the variation in each measure into the part shared by all countries, that is, the differences between issue groups that are common to every country, and the differences between countries (Table~\ref{tab:var_decomp}). For both measures, the part shared by all countries accounted for most of the variation: 88.4\% for GAI Interest and 85.5\% for GAI Sentiment. The remaining 12--15\% consisted of differences between countries and the sampling error of the cells. In GAI Interest, differences between countries in the shares of the issue groups accounted for 9.3\% of the variation, and sampling error for 2.2\%. In GAI Sentiment, differences in general GAI Sentiment accounted for 7.5\%, differences in how favorably particular issue groups were discussed beyond general GAI Sentiment (issue-specific GAI Sentiment) for 4.5\%, and sampling error for 2.5\%. Thus, which issue groups received more or less discussion, and which were discussed more or less favorably, followed the same overall pattern across countries (RQ1).

\begin{table*}[htbp]
\centering
\caption{Division of the variance in the \textit{baseline model}}
\label{tab:var_decomp}
{\footnotesize
\begin{tabular}{p{6.0cm}rr}
\toprule
Component & GAI Interest (log) & GAI Sentiment \\
\midrule
Part shared by all countries (issue-group random intercept) & 0.884 & 0.855\\
Differences between countries common to all issue groups (general GAI Sentiment; for GAI Interest, the country mean) & 0.001 & 0.075\\
\quad The six dimensions (fixed effects) & 0.001 & 0.029\\
\quad Country random intercept & 0.000 & 0.045\\
Residual & 0.115 & 0.070\\
\quad Differences between countries in GAI Interest or issue-specific GAI Sentiment & 0.093 [0.069, 0.118] & 0.045 [0.019, 0.066]\\
\quad Sampling error of the cells & 0.022 & 0.025\\
\bottomrule
\end{tabular}}
\begin{minipage}{\textwidth}
{\footnotesize Note: Shares of the total variance (Nakagawa and Schielzeth); indented rows are parts of the row above, and shares may not add up because of rounding. 39 countries $\times$ 8 issue groups = 312 cells. Brackets: 95\% interval that reflects the sampling of videos only. The share of general GAI Sentiment includes sampling error (Appendix~\ref{app:robust}). For GAI Interest, the model has no country random intercept (Section~\ref{sec:mixed_effects}).}
\end{minipage}
\end{table*}

\subsection{The Six Dimensions and GAI Interest (RQ2a)}

Despite these broad similarities, some differences between countries remained in all three aspects, and we therefore examined whether these differences were associated with the six dimensions (RQ2). We began with GAI Interest, that is, with whether the differences between countries in the shares of the issue groups were associated with the six dimensions (RQ2a). The six dimensions accounted for 3\% of these differences (Table~\ref{tab:stages}, second stage: adjusted $R^2=0.03$, permutation $p=0.26$), and their association with the country mean of GAI Interest was not significant either (first stage: adjusted $R^2=-0.05$, permutation $p=0.64$). None of the 48 per-group slopes differed from zero after the Holm adjustment (Appendix~\ref{app:slopes}). Thus, we found little evidence that the six dimensions are associated with GAI Interest (RQ2a).

\begin{table*}[htbp]
\centering
\caption{Two-stage tests of the association with the six dimensions}
\label{tab:stages}
{\footnotesize
\begin{tabular}{lrrrrr}
\toprule
Stage & $F$ & $df$ & $p_F$ & $p_{\mathrm{perm}}$ & $R^2_{\mathrm{adj}}$ \\
\midrule
\multicolumn{6}{l}{\textit{GAI Interest (log share)}}\\
\quad First stage & 0.72 & 6, 32 & 0.640 & 0.644 & $-0.047$\\
\quad Second stage & 1.19 & 42, 224 & 0.209 & 0.257 & $0.030$\\
\multicolumn{6}{l}{\textit{GAI Sentiment}}\\
\quad First stage & 3.49 & 6, 32 & 0.009 & 0.009 & $0.283$\\
\quad Second stage & 1.40 & 42, 224 & 0.065 & 0.110 & $0.059$\\
\bottomrule
\end{tabular}}
\begin{minipage}{\textwidth}
{\footnotesize Note: First stage: general GAI Sentiment (for GAI Interest, the mean over the eight issue groups) regressed on the six dimensions. Second stage: differences between countries, after removing the part shared by all countries and the country means, regressed on the six dimensions separately by issue group. $p_F$: from the $F$ distribution; $p_{\mathrm{perm}}$: from 99,999 random assignments of the countries' profiles on the six dimensions.}
\end{minipage}
\end{table*}

\subsection{The Six Dimensions and General GAI Sentiment (RQ2b)}

We next asked whether general GAI Sentiment, that is, how favorably a country discusses GAI across all issues, is associated with the six dimensions (RQ2b). The six dimensions as a set were associated with general GAI Sentiment and accounted for 28\% of its differences between countries (Table~\ref{tab:stages}, first stage: adjusted $R^2=0.28$, permutation $p=0.009$). The association held when any one country was left out and when sentiment was measured on the original texts (Appendix~\ref{app:robust}). Thus, unlike GAI Interest, general GAI Sentiment was associated with the six dimensions (RQ2b).

\begin{table*}[htbp]
\centering
\caption{Slopes of the six dimensions in the \textit{baseline model} for GAI Sentiment}
\label{tab:baseline}
{\footnotesize
\begin{tabular}{lrrrr}
\toprule
Dimension & $\beta$ & SE & $p$ & $p_{\mathrm{Holm}}$ \\
\midrule
PDI & $-0.0138$ & 0.0108 & 0.211 & 0.644\\
IDV & $-0.0231$ & 0.0102 & 0.030 & 0.172\\
MAS & $-0.0154$ & 0.0067 & 0.029 & 0.172\\
UAI & $0.0104$ & 0.0072 & 0.161 & 0.644\\
LTO & $-0.0048$ & 0.0080 & 0.553 & 0.644\\
IVR & $-0.0115$ & 0.0093 & 0.225 & 0.644\\
\bottomrule
\end{tabular}}
\begin{minipage}{\textwidth}
{\footnotesize Note: Slopes per standard deviation of the dimension. $t$ tests with 32 degrees of freedom; Holm adjustment over the six dimensions. For GAI Interest, the joint association of the six dimensions with the country mean was not significant (Table~\ref{tab:stages}, first stage), and these slopes are not shown.}
\end{minipage}
\end{table*}

\subsection{The Six Dimensions and Issue-Specific GAI Sentiment (RQ2c)}

Finally, we asked whether issue-specific GAI Sentiment, that is, how favorably a country discusses particular issue groups beyond its general GAI Sentiment, is associated with the six dimensions (RQ2c). The joint association of the six dimensions with the differences between countries in issue-specific GAI Sentiment was not significant, and the six dimensions accounted for only 6\% of these differences (Table~\ref{tab:stages}, second stage: adjusted $R^2=0.06$, permutation $p=0.11$). The joint association was not significant in 38 of the 39 fits that left out one country, nor with either measure of sentiment in the translation check (Appendix~\ref{app:robust}). Thus, as with GAI Interest, we found little evidence that the six dimensions are associated with issue-specific GAI Sentiment (RQ2c).

\begin{figure*}[htbp]
  \centering
  \includegraphics[width=0.9\textwidth]{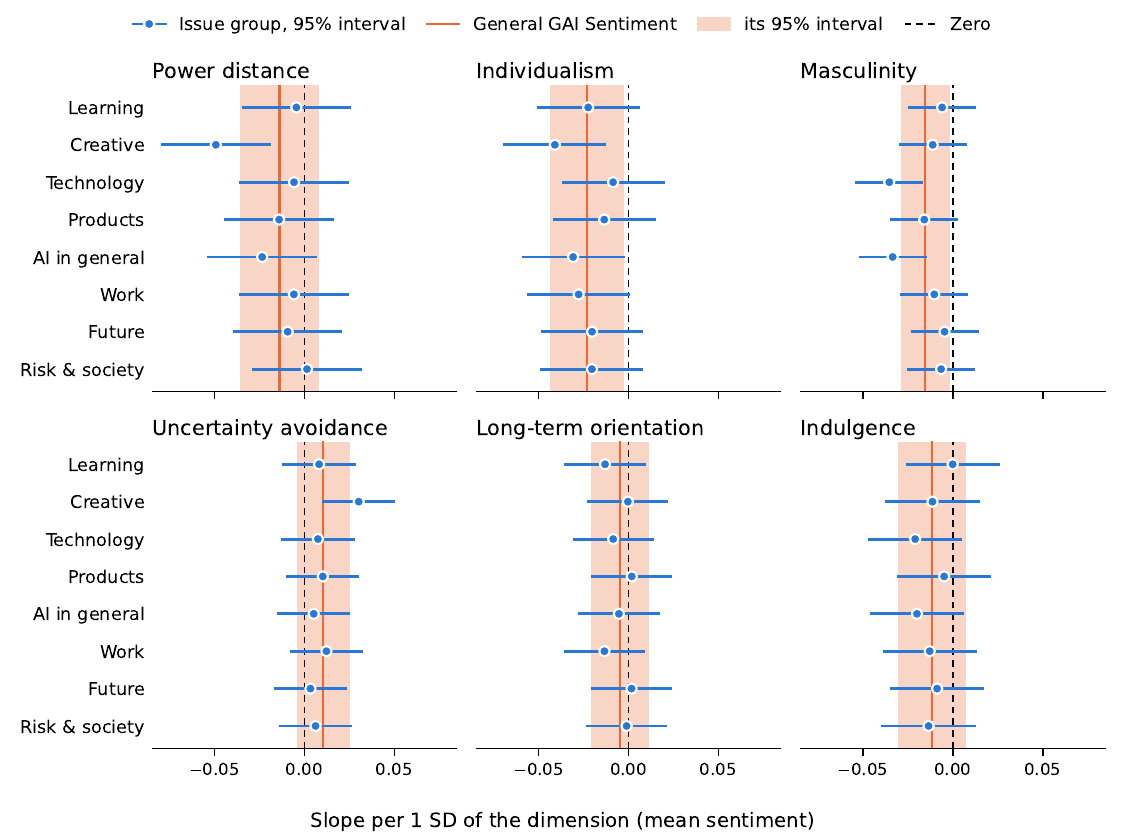}
  \caption{Slopes of GAI Sentiment on the six dimensions by issue group. Note: For each dimension, points show the slopes in the eight issue groups and horizontal bars their 95\% intervals. The solid vertical line is the slope for general GAI Sentiment (the country mean over the eight issue groups), and the band is its 95\% interval. The dashed line marks zero. Slopes are per standard deviation of the dimension. The intervals of the issue groups are $\pm 1.96$ standard errors of the interaction model (Appendix~\ref{app:slopes}), and the band uses a $t$ distribution with 32 degrees of freedom.}
  \label{fig:slopes}
\end{figure*}

Of the individual dimensions, individualism and masculinity had the largest slopes for general GAI Sentiment, and masculinity also had the only per-group slope that differed from zero (Fig~\ref{fig:slopes}). The slopes of individualism and masculinity for general GAI Sentiment were both negative (Table~\ref{tab:baseline}). A difference of one standard deviation on these dimensions corresponded to differences of about half and about a third, respectively, of the standard deviation of general GAI Sentiment across countries. Neither slope differed from zero after the Holm adjustment over the six dimensions ($p_{\mathrm{Holm}}=0.17$). Of the 48 per-group slopes for GAI Sentiment, only masculinity in \textit{Technology} differed from zero after the Holm adjustment ($\beta=-0.035$, $p_{\mathrm{Holm}}=0.039$; Appendix~\ref{app:slopes}), and this slope weakened when sentiment was measured on the original texts (Appendix~\ref{app:robust}).

\section{Discussion}

Previous studies related differences between countries in overall attitudes toward AI to national culture, but they could not tell in which aspect of public responses the association lies. We divided public responses into GAI Interest, general GAI Sentiment, and issue-specific GAI Sentiment and compared them across 39 countries. Our results suggest that countries are largely similar in how much and how favorably they discuss each issue, and that the association with the six dimensions lies mainly in general GAI Sentiment.

\subsection{Commonality of Public Responses across Countries (RQ1)}

Regarding RQ1, countries were highly similar both in how much they discussed each issue and in how favorably they discussed it: the part shared by all countries made up 88.4\% of the variation in GAI Interest and 85.5\% of that in GAI Sentiment (Table~\ref{tab:var_decomp}). The pattern of favorability across issues largely matches what we expected from previous studies in the Introduction. GAI has been presented as a tool that supports learning in education \cite{ray2023chatgpt, dai2025university}, and discussions of AI become more contested when they shift to labor, ethics, and broader social consequences \cite{qi2024excitements, thaiduong2026trust}. In our data, too, \textit{Learning and Education} was discussed favorably in all 39 countries, and \textit{Work and Economy}, \textit{Future of Humanity}, and \textit{Risk, Society, and Governance} were discussed unfavorably in all 39. One result differed from our expectation. We expected GAI to be discussed unfavorably in creative production \cite{miyazaki2024public, matatov2024examining}, but \textit{Creative Work and Entertainment} was close to neutral on average and was discussed favorably in 22 countries.

Differences between issue groups were much larger than differences between countries. Therefore, a finding about an issue in the search-visible discussion of one country is likely to be informative about the same issue in the discussion of another. Two factors affect the size of this commonality in opposite directions. Errors in translation, topic assignment, and sentiment classification remain in the differences between countries and may enlarge them. By contrast, the overlap of the data reduces them. A comment in the analyses appears on average in the data of 2.9 countries, and countries searched with the same term had nearly identical shares. The small differences between countries therefore show that YouTube searches from different countries make a similar discussion visible. Data on the people themselves are required to examine whether people in different countries agree.

\subsection{GAI Interest (RQ2a)}

Regarding RQ2a, the six dimensions were hardly associated with the differences between countries in GAI Interest (Table~\ref{tab:stages}). Countries searched with the same term shared most of their search-result videos and had nearly identical GAI Interest (Fig~\ref{fig:heatmap_topic_sentiment}a). This suggests that how much each issue is discussed on a platform depends on the videos the platform returns to each country's searches. Differences between countries in how much each issue is discussed on social media may therefore reflect the search environment rather than national culture. Testing this is a task for future work.

\subsection{General GAI Sentiment (RQ2b)}

Regarding RQ2b, the six dimensions as a set were associated with general GAI Sentiment (Table~\ref{tab:stages}), and individualism and masculinity had the largest slopes, both negative, although neither differed from zero after the Holm adjustment (Table~\ref{tab:baseline}). The six dimensions were hardly associated with GAI Interest. The differences in overall attitudes reported by Rauchfleisch et al.\ \cite{rauchfleisch2025winning} may therefore reflect differences in how favorably the same issues are discussed rather than differences in which issues are discussed.

Dimension by dimension, the individualism result has the same direction as previous studies. In Rauchfleisch et al., users in more individualistic countries were less likely to express a positive stance toward ChatGPT and more likely to express a negative one \cite{rauchfleisch2025winning}. In a meta-analysis of studies that used Hofstede's dimensions in technology acceptance models, Jan et al.\ found that higher individualism was associated with lower intention to use technology \cite{jan2024hofstede}. Power distance showed no clear association either in Rauchfleisch et al.\ or in our data. The direction for uncertainty avoidance differed: Rauchfleisch et al.\ found a less positive stance in countries with higher uncertainty avoidance, whereas our slope was small and positive. The negative slope of masculinity was not expected from these studies. Rauchfleisch et al.\ did not include masculinity, and Jan et al.\ found no robust direct effect of masculinity on technology acceptance \cite{jan2024hofstede}.

This association may also have another explanation. The seven countries searched in English (the United States, Canada, the United Kingdom, Australia, New Zealand, South Africa, and Singapore) share many of their search-result videos. All seven have masculinity scores above the median of the 39 countries, and all but one have individualism scores above the median. The four countries with the lowest general GAI Sentiment (the United States, Australia, the United Kingdom, and South Africa) are also among them. Part of the association with the six dimensions may therefore reflect the videos and comments shared on English-language YouTube rather than national culture.

\subsection{Issue-Specific GAI Sentiment (RQ2c)}

Regarding RQ2c, the joint association of the six dimensions with issue-specific GAI Sentiment was not significant (Table~\ref{tab:stages}), and only the per-group slope for masculinity in \textit{Technology} differed from zero (Fig~\ref{fig:slopes}). Wilczek et al.\ showed that people in countries with higher uncertainty avoidance were more likely to perceive AI risks as a lack of accountability \cite{wilczek2025government}. If this association appeared in issue-specific GAI Sentiment, countries with higher uncertainty avoidance would discuss \textit{Risk, Society, and Governance} less favorably, but the slope was small in our data (Appendix~\ref{app:slopes}).

\subsection{Implications for Research and Practice}

The findings have implications for cross-national research and for policy and practice. For cross-national research, a single measure of overall attitude toward AI cannot distinguish in which aspect of public responses an association with national culture lies. By measuring both how much and how favorably each issue is discussed, researchers can distinguish whether an association lies in GAI Interest, general GAI Sentiment, or issue-specific GAI Sentiment. For policy and practice, the findings suggest that GAI is discussed unfavorably on similar issues across countries. \textit{Work and Economy}, \textit{Future of Humanity}, and \textit{Risk, Society, and Governance} were discussed unfavorably in every country studied, whereas \textit{Learning and Education} was discussed favorably. Those communicating about GAI may therefore encounter similar concerns across national contexts when they address these issues.

\subsection{Limitations}

This study has several methodological and interpretive limitations. The first concerns the scope and representativeness of the YouTube data. YouTube is a globally popular platform, but its user demographics differ across countries, regions, generations, and social strata. In addition, users who post comments are likely to be more active and more willing to express opinions than users who only watch videos. Moreover, we do not observe the location of commenters, and a country's data contain all comments on the videos that its searches returned. Therefore, the responses analyzed here should not be interpreted as representing national public opinion as a whole. Rather, they capture the visible reactions of commenting users to GAI-related videos that each country's searches make visible within the YouTube environment.

The data of different countries overlap, because 48.7\% of the distinct videos were returned to two or more countries. The overlap occurs particularly among countries searched in the same language. Countries such as Mexico, Chile, and Peru therefore have nearly identical values. For the same reason, tests that treat the 39 countries as independent observations overstate the information in the data. In addition, we made the searches from addresses that geolocation services placed in each country, but we cannot observe how YouTube itself located these addresses. Japan was searched from a university network rather than through Tor. The country permutation tests keep the data of a country together, but they treat countries as exchangeable. Countries with shared videos and languages are not fully exchangeable. The overlap also makes countries more alike, so the differences between countries may be smaller here than they would be among countries with separate data.

The temporal structure of the dataset also requires caution. In this study, the observation window refers to the publication dates of the search-result videos, not to the dates on which comments were posted. For each video, we collected the comments that were available at the time of data collection in October 2026. We did not restrict comment dates to the publication month of the corresponding video. Videos and comments deleted before that time are missing, and the search results reflect YouTube's ranking at that time. As a result, the dataset is suitable for comparing responses attached to videos published during a given period. However, it should not be interpreted as a direct monthly time series of comment production or of change in public opinion.

A second limitation concerns multilingual measurement. We translated non-English comments into English before topic extraction and sentiment analysis. This procedure improves cross-national comparability, but it may also introduce measurement error. Translation may not preserve culture-dependent expressions, irony, humor, figurative language, or politically specific references with complete accuracy. Moreover, we conducted topic extraction and sentiment classification on English translations, so the downstream measures may partly reflect the assumptions and biases of English-centric models. The comparison with a multilingual model on the original texts showed high agreement for cells ($r=0.97$) but lower agreement for individual translated comments ($r=0.74$). The per-group slope for masculinity in \textit{Technology} was also weaker on the original texts. Topic extraction also involved choices. HDBSCAN left 58.2\% of the comments unassigned, and we then assigned them to the nearest topic. We grouped the topics based on our reading of top words and representative comments (Appendix~\ref{app:topics}).

A third limitation concerns the use of country-level scores on the six dimensions and the structure of the statistical models. The six dimensions broadly describe, for each country, which states its people tend to regard as desirable. Such broad descriptions simplify within-country heterogeneity and cannot capture contemporary, platform-specific, or issue-specific cultural dynamics. Therefore, the observed associations should be interpreted as relationships with broad country-level scores rather than with individual-level values. The scores for Ukraine and Moldova are estimates.

Finally, the analysis is observational and does not identify causal relationships. The associations between the six dimensions, issues, GAI Interest, and GAI Sentiment may reflect unobserved factors. Such factors include national media agendas, local policy debates, platform ranking dynamics, and major events around GAI. The results therefore clarify how public responses to GAI are patterned in this dataset, but they do not establish that national culture causes differences in GAI Interest or GAI Sentiment.

\section{Conclusion}

This study asked how similar countries are in GAI Interest and GAI Sentiment, and in which of GAI Interest, general GAI Sentiment, and issue-specific GAI Sentiment the differences between countries are associated with the six dimensions. In the YouTube discussion visible from searches in 39 countries, countries were largely similar in how much and how favorably they discussed each issue, and the six dimensions as a set were associated with general GAI Sentiment, whereas their associations with GAI Interest and issue-specific GAI Sentiment were not significant.
These results suggest that the differences in overall attitudes toward AI that have been related to national culture lie mainly in how favorably GAI is discussed across all issues. Those designing communication and governance strategies for GAI could therefore first address the issues of concern that countries share and then consider differences between countries in general GAI Sentiment.

\backmatter

\section*{Statements and Declarations}

\bmhead{Funding}
This work was partly supported by the Toyota Foundation D23-ST-0012 and Research Institute of Science and Technology for Society, Japan, Grant Number JPMJRS23L4.

\bmhead{Competing interests}
The authors have no competing interests to declare that are relevant to the content of this article.

\bmhead{Ethics approval}
We did not use account names or channel identifiers in the analysis. We do not report them in the manuscript, and we do not include them in any materials made publicly available. We did not collect private account information, contact information, or other non-public information. We report all results as values aggregated by country and issue group, and we do not analyze or identify individual users.

\bmhead{Data availability}
The data used in the statistical analyses will be made publicly available on GitHub (\url{https://github.com/HonnaShinichi/jcss-gai-youtube-comments}) upon acceptance of this article. The repository contains GAI Interest and GAI Sentiment by country and issue group, the countries' scores on Hofstede's six dimensions, the video identifiers returned by the searches in each country, and the search terms. The sources of the scores are given in the main text and Appendix~\ref{app:collection}. We do not redistribute the comment texts or their translations. Comments that are still public on YouTube can be collected again with the video identifiers.

\bmhead{Code availability}
The code for the text processing, the statistical analyses, and the figures will be made available in the same repository upon acceptance of this article. The main statistical tests and Figs~\ref{fig:heatmap_topic_sentiment}--\ref{fig:slopes} can be reproduced from the data in the repository. The steps that use individual comments, such as translation, sentiment scoring, topic extraction, and the bootstrap over videos, require the comment texts, which are not included.

\bmhead{Author contributions}
Conceptualization: Shinichi Honna, Taichi Murayama; Methodology, Software, Data curation, Formal analysis, Visualization, and Writing -- original draft: Shinichi Honna; Supervision: Taichi Murayama, Tsukasa Tanihara.

\bmhead{Use of AI tools}
The authors used a generative AI tool to assist in composing the English text and in writing the analysis code. The authors reviewed and edited the output and take full responsibility for the content of the article.

\begin{appendices}

\section{Details of the data collection and preparation}\label{app:collection}

\textbf{Searches.} We searched month by month from January 2018 to September 2026 (105 months). Each query consisted of the term in double quotation marks and date operators that restricted the results to videos published in that month. We set the region and interface-language parameters of the search page to the country and its language. In German, for example, the two forms of the term were ``Generative KI'' and ``Generative k\"unstliche Intelligenz''. We loaded each results page in a headless Chromium browser and scrolled until 100 videos were listed or five consecutive scrolls added no new video. We recorded the videos in YouTube's default order. When a cookie-consent page appeared, we rejected all non-essential cookies. When YouTube displayed a bot-check page, we did not respond to it, and the collection for that country stopped. We collected the remaining months in a later run.

\textbf{Internet addresses.} We made the searches from an internet address in the target country so that YouTube would treat each search as coming from that country. We searched Japan directly from a university network in Japan. For the other 38 countries, we routed the searches through the Tor network \cite{dingledine2004tor} and restricted the exit to relays located in the country. Before the collection, we listed the exit relays that Tor's relay directory placed in each country. We kept only the relays whose exit address was also placed in that country by an IP geolocation service (ipinfo.io). During the collection, we checked the browser's exit address before every search (for Japan, before every 20th search). We built a new Tor circuit when the address was neither placed in the country by a geolocation service nor one of the verified relays. The collection for the country stopped if three new circuits failed. We made the searches between 17 and 18 October 2026 (UTC).

\textbf{Search results.} Of the 8,190 searches (39 countries $\times$ 105 months $\times$ 2 term forms), 713 returned no video. The searches returned 119,327 distinct videos, or 300,368 country--video pairs. Of the distinct videos, 58,060 (48.7\%) were returned to two or more countries. For each country, some of its search-result videos were returned by no other country's search. Their share of the country's search-result videos ranged from 1.0\% (Chile) to 96.5\% (Korea). This share was low in countries that share a search term with other countries, such as Chile, Peru, Germany, Switzerland, and Mexico (1.0--2.2\%). By contrast, it was high in Turkey, Japan, and Korea (94.1--96.5\%).

\textbf{Comments.} For every video, we downloaded all comments and replies that YouTube displayed, in its ``Top comments'' order. We used code adapted from youtube-comment-downloader version 0.1.84 \cite{bouman2024ycd}. The comments posted on a video are the same from whichever country it is viewed, so we downloaded the comments of each video once, on 18 October 2026 (UTC). We downloaded them through up to 20 public relay servers of the VPN Gate project \cite{nobori2014vpngate} (15 in Japan, three in Korea, and two in the United States). We selected these servers from the project's public server list by score. In a pilot run, we downloaded 300 videos from the university network in Japan. The download finished for all 119,327 videos, and 45,686 of them had at least one comment. In total, we obtained 2,178,273 comments, and 38.8\% of them were replies.

\textbf{Translation.} We used the distilled NLLB-200 model with 600 million parameters and ran it through CTranslate2 with 8-bit weights. We used a beam size of 4 and a maximum of 512 tokens for input and output. For Chinese, we used the code for traditional script when the comment contained one of a list of common characters used only in traditional script. Otherwise, we used the code for simplified script. NLLB-200 does not support Serbian in Latin script, and we translated it with the code for Bosnian.

\textbf{Scores on the six dimensions.} For South Africa, the research data report the first four dimensions for the white population (``South Africa white''). They report LTO and IVR for the country, and we combined the two. Ukraine and Moldova lack the first four dimensions in the research data. For these countries, we used the estimates published by Hofstede Insights. The largest correlation between any two of the dimensions was $-0.74$ (PDI and IDV), and the variance inflation factors ranged from 1.13 (MAS) to 2.95 (PDI).

\section{Topics, top words, and groups}\label{app:topics}

The 71 topics of the BERTopic model, ordered by group and by the number of comments that HDBSCAN assigned to them. The search terms used for each country are given in Online Resource 1.

\begin{table*}[p]
\centering
\caption{Topics of the BERTopic model (continued in the next table)}
{\scriptsize
\begin{tabular}{p{1.9cm}rrp{8.5cm}}
\toprule
Group & Topic & Comments & Top words \\
\midrule
Learning & 3 & 36,468 & course, teacher, teaching, exam, school, class\\
Learning & 5 & 33,693 & hai, bhai, ka, se, bhi, ki\\
Learning & 20 & 9,274 & dataset, excel, data, int, node, data set\\
Learning & 49 & 3,711 & selenium, sir, java, error, hi, api\\
Learning & 56 & 3,374 & python, learn python, learn, course, programming, python course\\
Learning & 60 & 3,164 & data, data science, science, data scientist, scientist, analyst\\
Learning & 66 & 2,952 & regression, data, classification, logistic, model, variance\\
\midrule
Creative & 2 & 58,724 & music, song, voice, sound, songs, suno\\
Creative & 6 & 29,361 & art, artists, ai, artist, ai art, images\\
Creative & 8 & 16,850 & video, ai, videos, video ai, ai video, youtube\\
Creative & 11 & 13,192 & art, artists, artist, painting, paint, draw\\
Creative & 24 & 8,425 & movie, movies, film, actors, hollywood, films\\
Creative & 25 & 8,364 & game, games, play, gaming, gamer, gamers\\
Creative & 28 & 7,857 & book, read, books, write, writing, reading\\
Creative & 54 & 3,489 & ads, ad, advertising, commercial, commercials, advertisement\\
\midrule
Technology & 9 & 14,152 & water, energy, car, cars, electricity, nuclear\\
Technology & 18 & 9,515 & llms, llm, models, model, data, just\\
Technology & 19 & 9,345 & robot, robots, humans, humanoid, human, robotics\\
Technology & 23 & 8,649 & technology, tech, technological, technologies, people, innovation\\
Technology & 34 & 5,684 & learning, machine learning, machine, neural, deep learning, deep\\
Technology & 68 & 2,807 & math, calculator, mathematics, maths, mathematical, calculators\\
\midrule
Products & 7 & 17,696 & image, photoshop, adobe, images, photo, photos\\
Products & 12 & 11,800 & nvidia, gpu, amd, ram, gpus, rtx\\
Products & 22 & 8,872 & apple, iphone, samsung, phone, android, pro\\
Products & 30 & 7,312 & chatgpt, use chatgpt, using chatgpt, chat, ask, use\\
Products & 31 & 6,498 & gemini, google, geminis, use gemini, claude, chatgpt\\
Products & 32 & 6,018 & chatgpt, chatbot, chat, chatbots, ai, bot\\
Products & 37 & 5,400 & english, translation, language, translate, translator, languages\\
Products & 38 & 5,243 & free, subscription, credits, version, paid, credit\\
Products & 40 & 5,178 & gpt, gpt3, gpt4, gpt5, gpt2, gpts\\
Products & 48 & 4,132 & google, search, search engine, seo, googles, engine\\
Products & 55 & 3,405 & openai, openais, open, google, anthropic, api\\
Products & 61 & 3,052 & claude, claude code, opus, codex, code, cursor\\
Products & 62 & 3,038 & chat, gpt, chat gpt, gpt chat, use chat, use\\
Products & 65 & 3,000 & elon, musk, elon musk, musks, elons, hes\\
\bottomrule
\end{tabular}}
\end{table*}

\begin{table*}[p]
\centering
\caption{Topics of the BERTopic model (continued)}
{\scriptsize
\begin{tabular}{p{1.9cm}rrp{8.5cm}}
\toprule
Group & Topic & Comments & Top words \\
\midrule
AI in general & 0 & 124,401 & ai, intelligence, human, humans, people, going\\
AI in general & 17 & 10,326 & intelligence, brain, machines, machine, human, consciousness\\
AI in general & 51 & 3,550 & generative, generative ai, ai, ai generative, models, use generative\\
AI in general & 64 & 3,012 & use, using, useful, used, use dont, dont use\\
\midrule
Work & 4 & 34,223 & money, jobs, job, people, market, company\\
Work & 46 & 4,573 & doctor, cancer, doctors, medical, cure, medicine\\
Work & 59 & 3,220 & code, programming, coding, programmer, programmers, software\\
\midrule
Future & 26 & 8,184 & humanity, future, humans, human, world, species\\
Future & 39 & 5,182 & agi, asi, humans, human, ai, intelligence\\
Future & 41 & 4,903 & terminator, skynet, terminators, ultron, movie, like terminator\\
\midrule
Risk \& society & 16 & 10,624 & law, government, party, lawyers, judges, vote\\
Risk \& society & 45 & 4,648 & internet, social media, social, media, privacy, people\\
Risk \& society & 57 & 3,330 & news, media, journalists, journalism, fake news, bbc\\
\midrule
Geopolitics & 13 & 11,155 & china, chinese, chinas, united, united states, states\\
Geopolitics & 29 & 7,509 & japanese, japan, korea, korean, south, south korea\\
Geopolitics & 50 & 3,651 & russia, russian, ukraine, polish, ukrainian, poland\\
\midrule
Video content & 10 & 14,124 & eat, recipe, food, recipes, tea, cook\\
Video content & 14 & 10,899 & shes, woman, girl, like, just, relatable\\
Video content & 15 & 10,730 & truth, talk, lie, conversation, argument, lying\\
Video content & 36 & 5,563 & god, jesus, bible, christ, gods, lord\\
Video content & 43 & 4,736 & married, mother, wife, husband, father, mom\\
Video content & 69 & 2,744 & shirt, dress, jacket, wearing, clothes, tshirt\\
\midrule
Excluded & 1 & 80,247 & video, videos, channel, youtube, thank, great\\
Excluded & 21 & 9,270 & explanation, explained, thank, explanation thank, clear, sir\\
Excluded & 27 & 8,066 & greetings, spanish, colombia, argentina, venezuela, brazil\\
Excluded & 33 & 5,685 & episode, series, episodes, watch, watching, season\\
Excluded & 35 & 5,625 & thank thank, thank, thank regards, regards thank, turn thank, thank soon\\
Excluded & 42 & 4,874 & wow, cool, amazing, awesome, good, love\\
Excluded & 44 & 4,664 & 2026, 2025, 2024, 2023, 2022, 2030\\
Excluded & 47 & 4,334 & interview, interviewer, interviews, great interview, interviewee, great\\
Excluded & 52 & 3,519 & content, content thank, great content, good content, thank, content thanks\\
Excluded & 53 & 3,508 & laughing, laugh, laughed, funny, laughter, laughter laughter\\
Excluded & 58 & 3,229 & tutorial, tutorials, great tutorial, tutorial thank, thanks, thank\\
Excluded & 63 & 3,024 & helpful, helpful thank, helped, information, thank, glad\\
Excluded & 67 & 2,832 & oh god, god oh, oh, god, know oh, god dont\\
Excluded & 70 & 2,398 & years, ago, months, year, years ago, years years\\
\bottomrule
\end{tabular}}
\end{table*}

\section{Details of the models and tests}\label{app:stats}

\textbf{Baseline model.} In Eq~\ref{eq:mixed_model_crossed}, $u_i\sim\mathcal{N}(0,\sigma^2_{\mathrm{country}})$, $v_g\sim\mathcal{N}(0,\sigma^2_{\mathrm{group}})$, and $\varepsilon_{i,g}\sim\mathcal{N}(0,\sigma^2)$. The dependent variable $y_{i,g}$ was $\log \mathrm{Interest}_{i,g}$ for GAI Interest and $\bar{s}_{i,g}$ for GAI Sentiment. We estimated the model by restricted maximum likelihood (REML) with the statsmodels library \cite{seabold2010statsmodels}. The variance of the country random intercept of GAI Interest was estimated at zero, and we fitted the GAI Interest models without it. The baseline model leaves the differences between countries in GAI Interest in the residual, so we examine their association with the six dimensions in the second stage (Section~\ref{sec:culture}).

\textbf{Shares of the variance.} Following Nakagawa and Schielzeth \cite{nakagawa2013general}, we divided the total variance of the baseline model into four components. The components are fixed effects, country random intercept, issue-group random intercept, and residual variance:
\[
\mathrm{Var}(y)=
\mathrm{Var}(\hat{y}_{\mathrm{fixed}})
+\sigma^2_{\mathrm{country}}
+\sigma^2_{\mathrm{group}}
+\sigma^2.
\]
The share of the issue-group random intercept is the part shared by all countries. The shares of the fixed effects and of the country random intercept together are the differences between countries in general GAI Sentiment. The fixed-effect share is the part of these differences associated with the six dimensions. The residual contains the differences between countries in GAI Interest or in issue-specific GAI Sentiment and the sampling error of the cells.

\textbf{Sampling error.} The residual of the baseline model combines the differences between countries in GAI Interest or in issue-specific GAI Sentiment with the sampling error of the cells. To separate the two, we estimated the sampling error with a bootstrap over videos, the units that a search returns. We drew 2,000 samples of the 119,327 distinct search-result videos with replacement, including videos without comments, and recomputed the 312 cells in each sample. A video had the same weight in every country whose search returned it, so that the errors of countries that share videos remained correlated. Let $\hat{\varepsilon}^{(b)}_{i,g}$ be the residual of cell $(i,g)$ in sample $b$, and let $\nu$ be the residual degrees of freedom of the model. This number is 266 for GAI Sentiment, where the part shared by all countries and general GAI Sentiment are removed, and 298 for GAI Interest, where the part shared by all countries and the common slopes are removed. The sampling-error variance in the residual is then
\[
\hat{\sigma}^2_{\mathrm{error}} = \frac{1}{\nu}\sum_{i,g}\mathrm{Var}_b\bigl(\hat{\varepsilon}^{(b)}_{i,g}\bigr),
\]
and the variance of these differences between countries is $\hat{\sigma}^2-\hat{\sigma}^2_{\mathrm{error}}$. Because resampling adds the sampling error once more, the residual variance in the bootstrap samples is on average about $\hat{\sigma}^2+\hat{\sigma}^2_{\mathrm{error}}$. We therefore took the 95\% interval from the percentiles of the bootstrap residual variance minus $2\hat{\sigma}^2_{\mathrm{error}}$. As a check, we repeated the bootstrap with videos resampled independently within each country.

\textbf{Two-stage tests.} The first-stage regression gives an $F$ statistic with 6 and 32 degrees of freedom, and the second stage gives one with 42 and 224 degrees of freedom. We tested the slopes of the first stage with $t$ tests on 32 degrees of freedom. We obtained the $p$-values from country permutation tests. In each of 99,999 permutations, we randomly reassigned the countries' profiles on the six dimensions among the countries and recomputed the statistic. The $p$-value is the share of permutations, counting the observed assignment, in which the statistic was at least as large as the observed one.

\textbf{Per-group slopes.} The second stage jointly tests the deviations of the 48 slopes from the common slopes (42 degrees of freedom). We also estimated an \textit{interaction model} to see which issues and dimensions contribute to the second stage. In this model, we allowed the association between the six dimensions and the outcome to vary by issue group. The model is
\begin{align}
y_{i,g}
=
\alpha_g
+ \sum_{k=1}^{6}\beta_{k,g}\,X_{k,i}
+ u_i + \varepsilon_{i,g},
\label{eq:mixed_model_interaction}
\end{align}
where $\alpha_g$ is the fixed effect of issue group $g$ and $\beta_{k,g}$ is the slope of dimension $k$ in issue group $g$. The model yields $6 \times 8 = 48$ per-group slopes for each outcome. Fig~\ref{fig:slopes} shows the slopes for GAI Sentiment with 95\% intervals computed from the standard errors of this model. It also compares them with the slopes for general GAI Sentiment (the slopes of the first-stage regression).

We obtained the $p$-value of each slope from the country permutation described above, using the slope divided by its standard error as the statistic. We report these $p$-values adjusted by two procedures, both over the 48 slopes. The Benjamini--Hochberg procedure controls the false discovery rate \cite{benjamini1995controlling}, and the Holm procedure controls the probability of any false positive \cite{holm1979simple}.

\textbf{Model comparison.} We also checked the two stages from another angle by comparing three nested models estimated by maximum likelihood. Their successive steps correspond to the two stages. M0 has the issue-group fixed effects and the country random intercept only. For GAI Interest, it has the issue-group fixed effects only, so that the GAI Interest models are ordinary least squares. M1 adds the six dimensions with slopes common to all issue groups, and M2 is the interaction model described above (Eq~\ref{eq:mixed_model_interaction}). The step from M0 to M1 is the first stage, and the step from M1 to M2 is the second. We report likelihood-ratio tests between successive models and the Akaike and Bayesian information criteria (AIC and BIC). The comparison of the three nested models supports the same reading (Table~\ref{tab:model_comp}). For GAI Sentiment, adding the six dimensions with common slopes improved the fit (M1 over M0; permutation $p=0.009$) and gave the lowest AIC. By contrast, allowing the slopes to differ by issue group did not improve the fit in the permutation test (M2 over M1; $p=0.110$) and raised AIC. For GAI Interest, neither step improved the fit in the permutation tests, and M0 had the lowest AIC and BIC.

\begin{table*}[htbp]
\centering
\caption{Comparison of nested models (maximum likelihood)}
\label{tab:model_comp}
{\footnotesize
\begin{tabular}{lrrrrrr}
\toprule
Model & $k$ & log-lik. & $\Delta$AIC & $\Delta$BIC & LR ($df$) & $p$ \\
\midrule
\multicolumn{7}{l}{\textit{GAI Interest (log share)}}\\
\quad M0: issue group & 8 & 17.55 & 0.00 & 0.00 & &\\
\quad M1: + common slopes & 14 & 18.70 & +9.70 & +32.16 & 2.30 (6) & 0.891\\
\quad M2: per-group slopes & 56 & 48.28 & +34.55 & +214.21 & 59.16 (42) & 0.041\\
\multicolumn{7}{l}{\textit{GAI Sentiment}}\\
\quad M0: issue group & 9 & 492.73 & 0.00 & 0.00 & &\\
\quad M1: + common slopes & 15 & 502.56 & $-7.65$ & +14.81 & 19.65 (6) & 0.003\\
\quad M2: per-group slopes & 57 & 534.34 & +12.80 & +192.46 & 63.55 (42) & 0.017\\
\bottomrule
\end{tabular}}
\begin{minipage}{\textwidth}
{\footnotesize Note: M0: issue-group fixed effects and country random intercept (GAI Interest: issue-group fixed effects only, ordinary least squares); M1: M0 plus the six dimensions with common slopes; M2: per-group slopes (Eq~\ref{eq:mixed_model_interaction}). $k$: number of fixed effects and random-effect variances. $\Delta$AIC and $\Delta$BIC are relative to M0. LR: likelihood-ratio statistic against the preceding model; $p$: from the $\chi^2$ distribution. Country permutation $p$-values are given in Table~\ref{tab:stages}.}
\end{minipage}
\end{table*}

\section{Robustness checks}\label{app:robust}

\textbf{Procedure.} In addition to the bootstrap check described in Appendix~\ref{app:stats}, we used three checks to examine whether the results depend on particular countries, on the estimation, or on the translation. First, we repeated the two stages and the slope tests for GAI Sentiment 39 times, each time leaving out one country. The dimensions kept the standardization over the 39 countries. Second, we examined convergence and boundary estimates for every fit. Third, to examine whether translation affected GAI Sentiment, we drew a random sample of up to 3,000 comment records per country. We scored the original texts with the multilingual sentiment model \texttt{cardiffnlp/\allowbreak twitter\allowbreak-xlm\allowbreak-roberta\allowbreak-base\allowbreak-sentiment} (XLM-T) \cite{barbieri2022xlmt}, which does not require translation. We compared these scores with the scores of the English model on the English texts. We also repeated the two stages and the slope tests on the sample with each score.

\textbf{Bootstrap.} We resampled videos independently within each country, instead of over all countries together. This gave differences between countries of 9.1\% of the variance for GAI Interest and 4.3\% for issue-specific GAI Sentiment. General GAI Sentiment also contains sampling error. The bootstrap standard error of a country's general GAI Sentiment was 0.022 on average, against a standard deviation of 0.046 across countries.

\textbf{Model fits.} All six GAI Sentiment fits (three models, REML and maximum likelihood) converged. The country variance was not close to zero in any of them (its smallest ratio to the residual variance was 0.53). For all GAI Sentiment fits, statsmodels warned that the estimate may lie on the boundary of the parameter space. When we multiplied GAI Sentiment by 100, three optimizers (BFGS, Powell, and Nelder--Mead) gave the same estimates and variance shares as one another and no warning.

\textbf{Leave-one-country-out.} We repeated the tests for GAI Sentiment 39 times, each time leaving out one country, to check whether single countries drove the results. We found that the first stage had permutation $p<0.05$ in all 39 fits (largest, 0.026, without the United States). The $p$-value of the second stage ranged from 0.027 (without Hungary, the one fit with $p<0.05$) to 0.192. The MAS slope in \textit{Technology} ranged from $-0.041$ to $-0.030$, with unadjusted $p<0.05$ in all 39 fits and $p_{\mathrm{Holm}}<0.05$ in 12. The MAS slope in \textit{AI in General} ranged from $-0.039$ to $-0.026$. It had unadjusted $p<0.05$ in 38 fits (the exception was the fit without Sweden) and $p_{\mathrm{Holm}}$ of at least 0.05 in all 39.

\textbf{Translation check.} We compared the scores of XLM-T on the original texts with those of the English model to check whether translation affected GAI Sentiment. The sample contained 73,870 records in the eight issue groups. The two scores correlated at $r=0.83$ for comments ($r=0.74$ for translated comments and $r=0.87$ for comments written in English), $r=0.97$ for cells, and $r=0.87$ for general GAI Sentiment. When we repeated the tests on the sample, the first stage held with both scores ($F=4.48$, permutation $p=0.002$, with the English model; $F=3.55$, $p=0.008$, with XLM-T). The second stage gave $p=0.49$ ($F=0.99$) and $p=0.060$ ($F=1.44$). The common slopes of MAS and IDV were weaker with XLM-T. The MAS slope was $-0.014$ ($p=0.060$) against $-0.016$ ($p=0.018$), and the IDV slope was $-0.018$ ($p=0.093$) against $-0.024$ ($p=0.019$). The MAS slope in \textit{AI in General} was $-0.038$ with the English model ($p=0.005$) and $-0.037$ with XLM-T ($p=0.003$). The MAS slope in \textit{Technology} was weaker with XLM-T ($-0.020$, $p=0.060$) than with the English model ($-0.032$, $p=0.002$). The smallest $p_{\mathrm{Holm}}$ on the sample was 0.107 with the English model and 0.148 with XLM-T. We thus found that the association between the six dimensions and general GAI Sentiment held under both measures of sentiment. We also found that the slopes of single dimensions and the MAS slope in \textit{Technology} were partly sensitive to the measure.

\section{All per-group slopes of the interaction model}\label{app:slopes}

Slope per standard deviation of the dimension (standard error). Marks refer to country permutation $p$-values of the test against zero: $^{\dagger}$ unadjusted $p<0.05$; $^{*}$ Benjamini--Hochberg $q<0.05$; $^{**}$ Holm-adjusted $p<0.05$ (over the 48 slopes of the outcome).

\begin{table*}[p]
\centering
\caption{Per-group slopes of the interaction model}
{\scriptsize
\begin{tabular}{lrrrrrr}
\toprule
Group & PDI & IDV & MAS & UAI & LTO & IVR \\
\midrule
\multicolumn{7}{l}{\textit{GAI Interest (log share)}}\\
\quad Learning & $0.050$ & $-0.053$ & $0.041$ & $-0.088$ & $-0.068$ & $-0.036$\\
 & (0.064) & (0.060) & (0.039) & (0.043) & (0.047) & (0.055)\\[2pt]
\quad Creative & $0.009$ & $0.115$$^{\dagger}$ & $-0.002$ & $-0.018$ & $0.062$ & $0.005$\\
 & (0.064) & (0.060) & (0.039) & (0.043) & (0.047) & (0.055)\\[2pt]
\quad Technology & $-0.018$ & $-0.001$ & $-0.086$$^{\dagger}$ & $-0.016$ & $-0.015$ & $-0.006$\\
 & (0.064) & (0.060) & (0.039) & (0.043) & (0.047) & (0.055)\\[2pt]
\quad Products & $-0.001$ & $-0.027$ & $0.004$ & $0.015$ & $0.002$ & $-0.027$\\
 & (0.064) & (0.060) & (0.039) & (0.043) & (0.047) & (0.055)\\[2pt]
\quad AI in general & $0.008$ & $0.013$ & $0.027$ & $0.040$ & $-0.029$ & $0.058$\\
 & (0.064) & (0.060) & (0.039) & (0.043) & (0.047) & (0.055)\\[2pt]
\quad Work & $-0.025$ & $-0.037$ & $-0.009$ & $0.032$ & $0.078$ & $0.029$\\
 & (0.064) & (0.060) & (0.039) & (0.043) & (0.047) & (0.055)\\[2pt]
\quad Future & $-0.081$ & $-0.048$ & $-0.041$ & $0.127$$^{\dagger}$ & $-0.046$ & $0.044$\\
 & (0.064) & (0.060) & (0.039) & (0.043) & (0.047) & (0.055)\\[2pt]
\quad Risk \& society & $-0.060$ & $-0.081$ & $0.033$ & $0.042$ & $0.054$ & $0.054$\\
 & (0.064) & (0.060) & (0.039) & (0.043) & (0.047) & (0.055)\\[2pt]
\midrule
\multicolumn{7}{l}{\textit{GAI Sentiment}}\\
\quad Learning & $-0.004$ & $-0.022$ & $-0.006$ & $0.008$ & $-0.013$ & $0.000$\\
 & (0.016) & (0.015) & (0.010) & (0.010) & (0.012) & (0.013)\\[2pt]
\quad Creative & $-0.049$$^{\dagger}$ & $-0.041$$^{\dagger}$ & $-0.011$ & $0.030$$^{\dagger}$ & $0.000$ & $-0.011$\\
 & (0.016) & (0.015) & (0.010) & (0.010) & (0.012) & (0.013)\\[2pt]
\quad Technology & $-0.006$ & $-0.009$ & $-0.035$$^{**}$ & $0.008$ & $-0.009$ & $-0.021$\\
 & (0.016) & (0.015) & (0.010) & (0.010) & (0.012) & (0.013)\\[2pt]
\quad Products & $-0.014$ & $-0.014$ & $-0.016$$^{\dagger}$ & $0.010$ & $0.002$ & $-0.005$\\
 & (0.016) & (0.015) & (0.010) & (0.010) & (0.012) & (0.013)\\[2pt]
\quad AI in general & $-0.023$ & $-0.031$ & $-0.033$$^{\dagger}$ & $0.005$ & $-0.005$ & $-0.020$\\
 & (0.016) & (0.015) & (0.010) & (0.010) & (0.012) & (0.013)\\[2pt]
\quad Work & $-0.006$ & $-0.028$ & $-0.010$ & $0.012$ & $-0.013$ & $-0.013$\\
 & (0.016) & (0.015) & (0.010) & (0.010) & (0.012) & (0.013)\\[2pt]
\quad Future & $-0.009$ & $-0.020$ & $-0.005$ & $0.003$ & $0.002$ & $-0.009$\\
 & (0.016) & (0.015) & (0.010) & (0.010) & (0.012) & (0.013)\\[2pt]
\quad Risk \& society & $0.001$ & $-0.020$ & $-0.006$ & $0.006$ & $-0.001$ & $-0.013$\\
 & (0.016) & (0.015) & (0.010) & (0.010) & (0.012) & (0.013)\\[2pt]
\bottomrule
\end{tabular}}
\end{table*}

\end{appendices}

\bibliography{references_en9}

\end{document}